\documentclass[aps,prl,reprint,superscriptaddress,longbibliography,floatfix]{revtex4-2}
\usepackage[T1]{fontenc}
\usepackage[utf8]{inputenc}
\usepackage{amsmath,amssymb,mathtools}
\usepackage{graphicx}
\usepackage{siunitx}
\usepackage{xcolor}
\usepackage{microtype}
\usepackage[colorlinks=true,linkcolor=blue,citecolor=blue,urlcolor=blue]{hyperref}
\usepackage{placeins}
\graphicspath{{figures/}}

\newcommand{\dd}{\mathrm{d}}
\newcommand{\bra}[1]{\langle #1|}
\newcommand{\ket}[1]{|#1\rangle}
\newcommand{\GsDevMax}{4\times10^{-7}}
\newcommand{\ExtrapDevMax}{1.2\times10^{-9}}
\newcommand{\BasisMDiffMax}{10^{-9}}
\newcommand{\FloorMTwentyFour}{3\times10^{-7}}
\newcommand{\WirePolSigmaWord}{twice}
\newcommand{\PairCorrVmcMax}{2\times10^{-3}}
\newcommand{\PairCorrLrdmcMax}{4\times10^{-3}}
\newcommand{\QmcPairSpread}{3\times10^{-3}}
\newcommand{\LuttingerDevMax}{10^{-5}}
\newcommand{\SigmaWidthPct}{4}
\newcommand{\LineDevChiSixtyFour}{1.3}
\newcommand{\LineDevChiThirtyTwo}{2}
\newcommand{\SumRuleDevMax}{1.1\times10^{-4}}
\newcommand{\PoleSpacingChiThirtyTwo}{0.27}
\newcommand{\PoleSpacingChiSixtyFour}{0.11}
\newcommand{\ThresholdOffsetChiSixteen}{1.3\times10^{-2}}
\newcommand{\ThresholdOffsetChiThirtyTwo}{6\times10^{-3}}
\newcommand{\NormSqDev}{2\times10^{-11}}
\newcommand{\KrylovLineChange}{3\times10^{-6}}
\newcommand{\BasisLineChange}{10^{-6}}
\newcommand{\QuadChangeInv}{10^{11}}
\newcommand{\ApplMsChiOneTwentyEight}{1.4}
\newcommand{\ApplMsChiTwoFiftySix}{12}
\newcommand{\ApplExponent}{2.98}
\newcommand{\ApplRatioWord}{three}

\begin{document}

\title{Transfer-Matrix Calculus for the One-Dimensional \texorpdfstring{\\}{} Many-Body Schr\"odinger Equation in the Continuum}

\author{Qi Yang}
\email{qiyang@mail.ustc.edu.cn}
\affiliation{Institute for Theoretical Physics, University of Amsterdam, 1098 XH Amsterdam, The Netherlands}
\author{Philippe Corboz}
\affiliation{Institute for Theoretical Physics, University of Amsterdam, 1098 XH Amsterdam, The Netherlands}

\date{\today}

\begin{abstract}
We present an efficient tensor network method for solving the many-body Schr\"odinger equation in the thermodynamic limit for particles in one dimension that interact through a general pair potential.  The method is based on the gap-basis matrix product state (MPS), an ansatz in which we expand the wave function in an orthonormal basis of functions of the gaps between neighboring particles and describe the entanglement between the gaps with an infinite MPS (iMPS).  With the transfer-matrix calculus that we developed recently, the energy, the correlations, and the excitations follow from the Laplace transform of the transfer matrix, and the standard iMPS algorithms apply directly to this ansatz.  Our approach yields ground-state energies, correlation functions, excitation spectra, and real-frequency dynamical structure factors without analytic continuation.  For contact and inverse-square interactions, the results reproduce the exact solutions with high accuracy, and for the Coulomb interaction they agree with quantum Monte Carlo results.
\end{abstract}

\maketitle

Interacting quantum particles in one dimension appear throughout physics, as ultracold atoms in the tubes of an optical lattice~\cite{Cazalilla2011} and as electrons in quantum wires~\cite{Schulz1993,CasulaSorellaSenatore2006,LeeDrummond2011}.  For identical particles with a pair potential $V$, the Hamiltonian is
\begin{equation}
H=-\frac12\sum_i\partial_{x_i}^2+\sum_{i<j}V(x_j-x_i)\qquad(\hbar=m=1).
\label{eq:H}
\end{equation}
The models with contact and inverse-square interactions are exactly solvable~\cite{LiebLiniger1963,Calogero1969,Calogero1971,Sutherland1971}, but for a general pair potential the Schr\"odinger equation must be solved numerically.  Quantum Monte Carlo (QMC) yields accurate ground-state energies and static correlations~\cite{CasulaSorellaSenatore2006,LeeDrummond2011}, but obtaining dynamical correlation functions, such as the dynamical structure factor $S(q,\omega)$, requires analytic continuation of imaginary-time data, an ill-posed inverse problem~\cite{JarrellGubernatis1996,DePalo2008}.  Neural-network quantum states have also been applied to finite systems of particles in continuous space~\cite{Ruggeri2018,Pescia2022,Pfau2024,ZhangWangWang2024,Nys2024}.%

For lattice models, matrix product states (MPS)~\cite{White1992,Schollwoeck2011} enable accurate calculations of ground states directly in the thermodynamic limit~\cite{McCulloch2008}, as well as of excitation spectra and $S(q,\omega)$ at real frequencies~\cite{Haegeman2012,Vanderstraeten2019TangentSpace}.  Continuous matrix product states (cMPS)~\cite{VerstraeteCirac2010,Osborne2010,Barrett2013,HaegemanCMPS2013,Draxler2013,Chung2015,Quijandria2014,HaegemanQGP2017,Draxler2017,TilloyCirac2019} extend MPS to continuous space.  A cMPS describes the particles as a quantum field in second quantization and is specified by two $\chi\times\chi$ matrices, where $\chi$ is its bond dimension.

Calculations with cMPS face two problems.  First, the algorithms for cMPS lag behind those for lattice MPS in terms of efficiency.  A lattice MPS can be optimized by the density-matrix renormalization group (DMRG) and related algorithms, which solve a local eigenvalue problem for one tensor at a time~\cite{White1992,ZaunerStauber2018}, whereas a cMPS is typically optimized by imaginary-time evolution~\cite{Haegeman2010}, gradient descent~\cite{GanahlRinconVidal2017,Tuybens2022,TangTuybensHaegeman2025}, or lattice algorithms on successively finer lattices~\cite{GanahlVidal2018}.  Second, evaluating the energy costs $O(\chi^6)$ unless it can be evaluated iteratively, as for contact and exponential interactions~\cite{HaegemanCMPS2013,HaegemanThesis2011}.  cMPS calculations have reached $\chi=256$ and $128$ in these two cases~\cite{GanahlRinconVidal2017}, but at most $\chi=32$ for other potentials, and only for ground states~\cite{LukinSotnikov2022,PengPanYiShi2024}.

In this Letter, we overcome both limitations.  First, we combine the gap representation of first-quantized MPS~\cite{LiWaintal2026} with an expansion in orthonormal basis functions~\cite{Iblisdir2007,Hong2022,Hong2025,Dutta2022}.  By expanding the dependence on each gap between neighboring particles in $M$ basis functions, we obtain a standard infinite MPS (iMPS)~\cite{Schollwoeck2011} representation of the continuum wave function, which we call a gap-basis MPS.  Second, we treat the pair potential with the transfer-matrix calculus (TMC) that we developed recently~\cite{Yang2026TransferMatrixFunctions,YangCorboz2026}, which expresses the pair interaction as a function of the transfer matrix in the thermodynamic limit.  In Ref.~\cite{YangCorboz2026} we applied TMC to particles on a lattice in first quantization, where the interaction energy, a sum over the distances between particles, takes the form of a generating function of the transfer matrix.  Here we take this idea one step further: in the continuum limit, the generating function becomes an integral transform, the Laplace transform $T(s)$ of the transfer matrix.  This single function of a complex variable describes the interaction energy, the correlations, and the excitation spectrum at once.  Integrated over $s$ it yields the interaction energy for a general pair potential, on the imaginary axis the static structure factor, and with its argument shifted by $\pm iq$ the excitation spectrum at momentum $q$.  With TMC, the variational uniform MPS algorithm (VUMPS)~\cite{ZaunerStauber2018}, the excitation ansatz~\cite{Haegeman2012,Vanderstraeten2019TangentSpace}, and the tangent-space Krylov method for spectral functions~\cite{Kovalska2026} can be applied to a general pair potential at a cost of $O(\chi^3)$ per step.

We benchmark the method for contact, inverse-square, and Coulomb interactions against exact solutions and QMC results for quantities ranging from the ground-state energy to $S(q,\omega)$.  We use bond dimensions up to $\chi=256$, eight times the largest $\chi$ used in previous cMPS calculations for potentials that cannot be evaluated iteratively.  For the contact and inverse-square interactions, the energy at $\chi=128$ agrees with the exact solutions to within a relative deviation of $\GsDevMax$.  Our results for electrons in a quantum wire agree with diffusion Monte Carlo energies, while the dynamical structure factor $S(q,\omega)$ for the inverse-square potential agrees well with the exact solution.

\paragraph{Ansatz.}
In the thermodynamic limit at density $n$, we consider the following ansatz for the continuum wave function, the gap-basis MPS,
\begin{equation}
\Psi_A(\mathbf x)=\!\sum_{\{m_i\}}\!(\cdots A^{m_1}\!A^{m_2}\cdots)\,\psi_{m_1}\!(r_1)\psi_{m_2}\!(r_2)\cdots.
\label{eq:state}
\end{equation}
The index $i$ labels the particles in their order along the line.  Particle $i$ is at position $x_i$, with $\mathbf x=(\dots,x_1,x_2,\dots)$.  As in the first-quantized MPS of Refs.~\cite{LiWaintal2026,YangCorboz2026}, the ansatz describes particle $i$ by the gap $r_i=x_i-x_{i-1}$ to the preceding particle.  The density enters through the mean gap $\langle r\rangle=1/n$, which we fix during the optimization using the pressure as a Lagrange multiplier (End Matter).  The $\psi_m(r)$ are real orthonormal basis functions of the gap, and the $A^m$ are $\chi\times\chi$ matrices.  Equation~\eqref{eq:state} is an iMPS in the product basis $\prod_i\psi_{m_i}(r_i)$, with one physical index $m_i$ per particle.  After summation over the indices $m_i$, we obtain $\Psi_A(\mathbf x)=(\cdots A(r_1)A(r_2)\cdots)$, with the matrix-valued function $A(r)=\sum_m\psi_m(r)A^m$ of a single gap.

The ansatz involves two independent truncations.  The number $M$ of basis functions, corresponding to the dimension of the physical index of the iMPS, controls how accurately the dependence of the wave function on each gap is represented, including its behavior at contact.  The bond dimension $\chi$, the dimension of the virtual indices (the row and column indices of the matrices $A^m$), controls how accurately the entanglement between the gaps is captured.  Convergence with respect to $M$ and $\chi$ can thus be studied separately.  This separation is the essential difference from a cMPS, in which both aspects are governed by the same two $\chi\times\chi$ matrices.  Unless stated otherwise, we use $M=48$ for fermions and hard-core bosons and $M=32$ for bosons with a contact interaction.

We impose the conditions on the wave function at contact, $r=0$, through the choice of basis functions.  For fermions and hard-core bosons the wave function vanishes when two particles meet.  Laguerre functions with the generalized Laguerre polynomials $L_m^{(2)}$ and a decay rate $\kappa$,
\begin{equation}
\psi_m(r)\propto r\,e^{-\kappa r/2}L_m^{(2)}(\kappa r),\qquad m=0,\dots,M-1,
\label{eq:basis}
\end{equation}
vanish at $r=0$, so that Eq.~\eqref{eq:state} satisfies this condition for all matrices $A^m$, and the ground-state search remains a standard, unconstrained iMPS problem.  For bosons with a contact interaction, $A(0)$ is finite, and we instead use $\psi_m(r)\propto e^{-\kappa r/2}L_m(\kappa r)$ with the ordinary Laguerre polynomials $L_m$.  The Laguerre functions are orthonormal on $r\geq0$, and their matrix elements and integral transforms can be evaluated analytically.  Because the Laguerre functions form a complete basis on $r\geq0$, Eq.~\eqref{eq:state} represents any square-integrable matrix-valued function $A(r)$ in the limit $M\to\infty$.  In particular, it contains every cMPS of the same bond dimension $\chi$, for which $A(r)=e^{Xr}Y$ (End Matter).

\paragraph{Energy as a transfer-matrix function.}
In the basis $\psi_m$, the energy of the ansatz~\eqref{eq:state} can be expressed as a function of its transfer matrices, allowing standard iMPS algorithms to be applied directly using TMC.  For a one-site operator $O$, which acts on a single gap, we define the transfer matrix $T_O=\sum_{m'm}O_{m'm}\,A^m\otimes\bar A^{m'}$, where $O_{m'm}$ are the matrix elements of $O$ in the basis $\psi_m$.  For an operator that multiplies the wave function by a function $O(r)$ of the gap, $T_O=\int_0^\infty\dd r\,O(r)\,\mathcal T(r)$, with the single-gap transfer matrix $\mathcal T(r)=A(r)\otimes\bar A(r)$.  Because the basis is orthonormal, the identity operator $O=1$ gives the ordinary transfer matrix $T_1=\sum_mA^m\otimes\bar A^m$, with the left and right fixed points $\bra L$ and $\ket R$, normalized to $\langle L|R\rangle=1$.  We consider pair potentials that admit a Laplace representation, $V(x)=\int_0^\infty\dd s\,v(s)\,e^{-sx}$ with the Laplace weight $v(s)$, which generalizes the sums of exponentials used for cMPS~\cite{HaegemanThesis2011,HaegemanCMPS2013}; other potentials are discussed in the End Matter.  Since the distance between two particles is a sum of gaps, the exponential $e^{-sx}$ factorizes into a product of one-site operators $e^{-sr}$.  We denote by $T(s)$ the transfer matrix $T_O$ of $O=e^{-sr}$, the Laplace transform of $\mathcal T(r)$, so that $T(0)=T_1$.  In the thermodynamic limit, the kinetic and potential energies per particle are then given exactly by (see the End Matter for a derivation)
\begin{equation}
\begin{aligned}
e_{\rm kin}&=\tfrac12\langle\lvert\partial_{x_i}\Psi\rvert^2\rangle=\bra LT_{\mathcal K}\ket R-\operatorname{Re}\bra LT_{\mathcal D^{\mathsf T}}T_{\mathcal D}\ket R,\\
e_{\rm pot}&=\sum_{j>i}\langle V(x_j-x_i)\rangle=\int_0^\infty\!\dd s\,v(s)\Bigl[G(s)-\frac{n}{s}\Bigr],\\
G(s)&=\sum_{\ell\geq1}\bra LT(s)^\ell\ket R=\bra{L}T(s)\bigl[1-T(s)\bigr]^{-1}\ket{R},
\end{aligned}
\label{eq:eint}
\end{equation}
where $\mathcal K_{m'm}=\int_0^\infty\dd r\,\partial_r\psi_{m'}\,\partial_r\psi_m$ and $\mathcal D_{m'm}=\int_0^\infty\dd r\,\psi_{m'}\,\partial_r\psi_m$ are the matrix elements of one-site derivative operators, and $\ell$ is the number of gaps separating the two particles.  Because $\partial_{x_i}=\partial_{r_i}-\partial_{r_{i+1}}$, the kinetic energy involves only one-site and nearest-neighbor terms, while a contact interaction contributes a one-site term (End Matter).  The function $G(s)$ is the Laplace transform of the density correlation function $\langle\rho(x)\rho(0)\rangle/n=ng(x)$ for $x>0$, where $\rho(x)=\sum_j\delta(x-x_j)$ is the density operator and $g(x)$ is the pair correlation function.  The term $n/s$ subtracts the uniform neutralizing background of a Coulomb gas and is absent for other potentials.  For every $V(x)$, the potential energy follows from the same function $G(s)$ of $T(s)$.  We describe the numerical evaluation of the integral over $s$ in the End Matter.

\begin{figure}[t]
\centering
\includegraphics[width=\columnwidth]{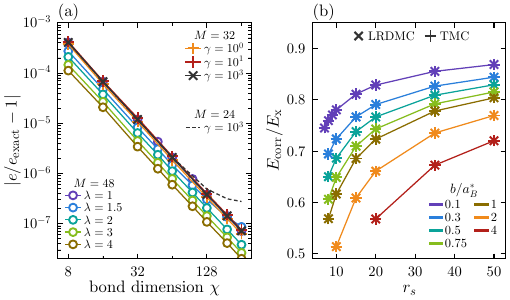}
\caption{Ground-state energy of exactly solvable gases and of electrons in a quantum wire.  (a)~Relative deviation $\lvert e/e_{\rm exact}-1\rvert$ of the energy per particle against the bond dimension $\chi$.  Circles show the Calogero--Sutherland gas and the other symbols the Lieb--Liniger gas, each with the number $M$ of basis functions given in the legend.  (b)~Ratio $E_{\rm corr}/E_{\rm x}$ of the correlation energy to the exchange energy~\cite{CasulaSorellaSenatore2006} against $r_s$ for wires of width $b$.  Crosses show the lattice-regularized diffusion Monte Carlo (LRDMC) results of Ref.~\cite{CasulaSorellaSenatore2006} for electrons with spin, and plus signs show the TMC results at $\chi=32$ and $M=48$.}
\label{fig:energy}
\end{figure}

\paragraph{Ground-state energy.}
We first benchmark our method by computing the ground-state energies of two exactly solvable models.  For the Lieb--Liniger gas, with $V(x)=\gamma n\,\delta(x)$ and the dimensionless coupling $\gamma$, the Bethe ansatz gives the exact energy~\cite{LiebLiniger1963}.  This model serves as a standard benchmark for cMPS~\cite{VerstraeteCirac2010,GanahlRinconVidal2017,Tuybens2022}.  For the Calogero--Sutherland gas, with $V(x)=\lambda(\lambda-1)/x^2$, the potential is singular at contact, and the exact energy per particle is $\pi^2\lambda^2n^2/6$~\cite{Sutherland1971}.  The inverse-square potential enters our calculation exactly at every distance, including the singularity at contact.  For $1\leq\gamma\leq1000$ and $1\leq\lambda\leq4$, we compute the ground states for bond dimensions ranging from $\chi=8$ to $256$ [Fig.~\ref{fig:energy}(a)].  At $\chi=128$ the relative deviation of the energy from the exact value is at most $\GsDevMax$ for both gases, including the strongly coupled Lieb--Liniger gas at $\gamma=1000$.

The deviation of the energy from the exact value has two sources, the finite bond dimension of the iMPS and the incompleteness of the basis, both shown in Fig.~\ref{fig:energy}(a).  The former limits the entanglement, leading to an energy error that scales as $e(\chi)-e_{\rm exact}\propto\xi^{-2}$ for these gapless states~\cite{Tagliacozzo2008,Pollmann2009,Pirvu2012}.  Here $\xi=-1/\ln\lvert\mu_1\rvert$ is the correlation length of the iMPS, measured in transfer-matrix steps along the chain of particles, and $\mu_1$ is the subleading eigenvalue of $T(0)$.  At fixed $M$, the deviation stops decreasing with $\chi$ once it reaches the error of the basis.  For the Lieb--Liniger gas at $\gamma=1000$, the deviation saturates at $\FloorMTwentyFour$ for $M=24$ (dashed line), whereas for $M=32$ it follows the $\xi^{-2}$ scaling up to $\chi=256$.  Increasing $M$ beyond our default values changes the results far less than increasing $\chi$ (End Matter).  For the Calogero--Sutherland gas at $\lambda=2$, $3$, and $4$, the energy extrapolated in $1/\xi^2$ from the values at $\chi=128$, $192$, and $256$ agrees with the exact energy within a relative deviation of $\ExtrapDevMax$.

We next consider a model without a known exact solution, describing electrons in a quantum wire, and compare our energies with those from diffusion Monte Carlo.  The electrons interact through the Coulomb potential and are confined in the transverse directions by a harmonic potential of width $b$.  Projected onto the transverse ground state, the Coulomb potential becomes $V_b(x)=\sqrt\pi\,e^{x^2/4b^2}\operatorname{erfc}(\lvert x\rvert/(2b))/(2b)$~\cite{CasulaSorellaSenatore2006}, which is finite at $x=0$ and approaches $1/\lvert x\rvert$ at large distances.  We use effective atomic units, with the effective Bohr radius $a_B^*$, and define the density parameter $r_s=1/(2na_B^*)$.  The lattice-regularized diffusion Monte Carlo (LRDMC) results of Ref.~\cite{CasulaSorellaSenatore2006} are for electrons with spin, whereas our state describes spinless fermions, that is, spin-polarized electrons~\footnote{At low density, in the strongly correlated regime, the spin enters the energy only through the exchange between neighboring electrons.  This exchange is exponentially small, and the difference between the energies of electrons with spin and of spinless fermions lies below the resolution of the comparison.}.  We compute the energy at $\chi=32$ and $M=48$ for seven widths from $b=0.1\,a_B^*$ to $4\,a_B^*$ and for $r_s$ from 7 to 50 [Fig.~\ref{fig:energy}(b)].  For $r_s\geq20$ the ratio $E_{\rm corr}/E_{\rm x}$ of the correlation energy to the exchange energy agrees with the LRDMC result at every width.

To assess the accuracy of our method at higher densities, we compare our results with LRDMC and variational Monte Carlo (VMC) results for fully spin-polarized electrons at $b=a_B^*$, reported in Ref.~\cite{LeeDrummond2011}.  For $r_s$ from 1 to 20, our energy at $\chi=128$ agrees with the LRDMC energy within \WirePolSigmaWord{} its statistical error.  At every density in this range, our energy lies below the VMC energy or within its statistical error.  Both QMC energies are extrapolated from finite systems to the thermodynamic limit~\cite{CasulaSorellaSenatore2006,LeeDrummond2011}, whereas ours requires no such extrapolation.

\begin{figure}[t]
\centering
\includegraphics[width=\columnwidth]{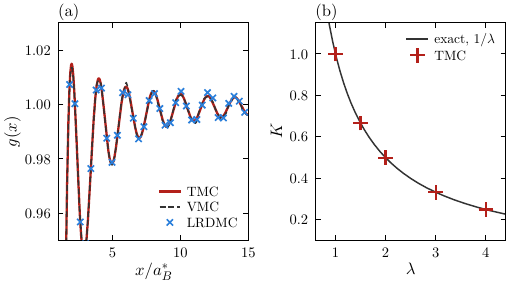}
\caption{Pair correlation function and Luttinger parameter.  (a)~Pair correlation function $g(x)$ of spin-polarized electrons in a wire of width $b=a_B^*$ at $r_s=1$.  The TMC result at $\chi=32$ and $M=48$ is compared with the VMC results and the LRDMC results of Casula \emph{et al.} reported in Ref.~\cite{LeeDrummond2011} for 39 electrons.  (b)~Luttinger parameter $K$ of the Calogero--Sutherland gas obtained from the derivatives of the energy at $\chi=32$ and $M=48$, compared with the exact value $1/\lambda$.}
\label{fig:correlations}
\end{figure}

\paragraph{Correlations.}
Next, we test how accurately the variational ground state reproduces density correlations, at short distances through the pair correlation function $g(x)$ and at long distances through the Luttinger parameter $K$.  In addition to the potential energy, the function $G(s)$ of Eq.~\eqref{eq:eint} provides access to the pair correlation function at arbitrary distances directly in the thermodynamic limit.  The static structure factor $S(q)$ is the density correlation $\langle\rho_q\rho_{-q}\rangle$ per particle, with the density operator $\rho_q=\sum_je^{-iqx_j}$.  On the imaginary axis, $s=iq$, the Laplace transform becomes a one-sided Fourier transform, so that $S(q)=1+2\operatorname{Re}G(iq)$ for every $q\neq0$ (End Matter).  We obtain $g(x)$ from the inverse Fourier transform of $S(q)-1$.  At short distances we compare $g(x)$ with the VMC results and the LRDMC results of Casula \emph{et al.} reported in Ref.~\cite{LeeDrummond2011} for 39 spin-polarized electrons in a wire of width $b=a_B^*$ at $r_s=1$.  Our $g(x)$ differs from the VMC result by at most $\PairCorrVmcMax$ and from the LRDMC result by at most $\PairCorrLrdmcMax$ [Fig.~\ref{fig:correlations}(a)].  These differences are comparable to the difference between the two QMC curves themselves, which reaches $\QmcPairSpread$, and they remain the same upon increasing $\chi$ from 32 to 128.

At long distances we characterize the density correlations by the Luttinger parameter $K$.  In a Luttinger liquid, the oscillations of $g(x)$ with a period equal to the mean interparticle spacing decay as $x^{-2K}$~\cite{Haldane1981,Cazalilla2011}; the smaller $K$, the slower the decay and the closer the gas is to a quasi-Wigner crystal~\cite{Schulz1993}.  Earlier cMPS calculations for interactions beyond the contact limit obtained $K$ by fitting the correlations at long distances and reported estimated uncertainties of 2 to 5\% at bond dimension $\chi=24$~\cite{RinconGanahlVidal2015,PengPanYiShi2024}.  We obtain $K$ from the energy alone, without fitting the correlations at long distances.  Galilean invariance gives $v_sK=\pi n$ for the sound velocity $v_s$, and the compressibility gives $v_s/K=(2e'+ne'')/\pi$~\cite{Haldane1981,Cazalilla2011}, where $e'$ and $e''$ are the first and second derivatives of the energy per particle with respect to the density.  Combining the two relations gives $K=\pi\sqrt{n/(2e'+ne'')}$.  We test this approach on the Calogero--Sutherland gas, whose Luttinger parameter is exactly $1/\lambda$~\cite{Sutherland1971}.  At $\chi=32$ and for $\lambda$ from 1 to 4, our values of $K$ agree with $1/\lambda$ within $\LuttingerDevMax$ [Fig.~\ref{fig:correlations}(b)].

\begin{figure}[t]
\centering
\includegraphics[width=\columnwidth]{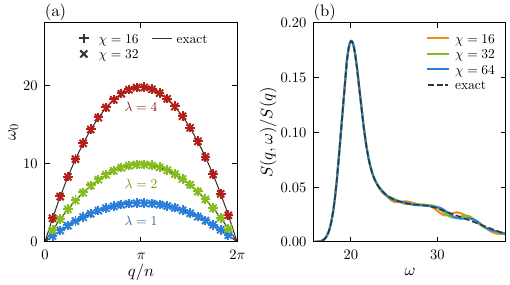}
\caption{Excitation spectrum of the Calogero--Sutherland gas.  (a)~Lowest excitation energy $\omega_0$ against the momentum $q$.  Plus signs and crosses show the TMC results at $\chi=16$ and $32$, respectively, for $\lambda=1$, $2$, and $4$, and black lines show the exact threshold $\omega_-(q)$.  (b)~Dynamical structure factor $S(q,\omega)$ at $q=3n$ and $\lambda=4$, normalized by $S(q)$ and convolved with a Gaussian of standard deviation $\sigma=1$.  The dashed line shows the exact result~\cite{Ha1994}, convolved in the same way.}
\label{fig:dispersion}
\end{figure}

\paragraph{Excitation spectrum at real frequencies.}
Finally, we show how to extend these ideas to the iMPS excitation ansatz~\cite{Haegeman2012,Vanderstraeten2019TangentSpace}, enabling the calculation of the excitation spectrum and the dynamical structure factor $S(q,\omega)$ at real frequencies.  The excitation ansatz is a plane wave with momentum $q$, an infinite sum over $j$ of states in which the center tensor of particle $j$ in the mixed canonical form~\cite{ZaunerStauber2018} is replaced by a new tensor $B(r)=\sum_m\psi_m(r)B^m$,
\begin{equation}
\Phi_q(\mathbf x)=\sum_je^{iqx_j}\,\bigl(\cdots A_L(r_{j-1})\,B(r_j)\,A_R(r_{j+1})\cdots\bigr),
\label{eq:exc}
\end{equation}
where $A_L$ and $A_R$ are the left- and right-canonical tensors.  In the gap basis, the phase across a gap $r$ is $e^{\pm iqr}$, which combines with the factor $e^{-sr}$ in the definition of $T(s)$, turning $T(s)$ into $T(s\mp iq)$.  Thus, in addition to the transfer-matrix functions required for the ground-state calculation, the excitation ansatz requires only those of $T(s\pm iq)$.  We use the tangent-space Krylov method~\cite{Kovalska2026} to approximate $S(q,\omega)$ at real frequencies as a finite sum of poles.  As the initial state for constructing the Krylov basis, we use $\rho_q^\dagger\ket\Psi$, which lies within the variational space of the excitation ansatz (End Matter).

We benchmark our results against the exact dynamical structure factor of the Calogero--Sutherland gas~\cite{Ha1994}, focusing on the continuum threshold and the spectral line shape.  For $q<2\pi n$ the density excitations form a continuum above the threshold $\omega_-(q)=\lambda q(2\pi n-q)/2$.  At finite $\chi$ the iMPS has a finite correlation length $\xi$, which opens an energy gap proportional to $1/\xi$.  For $\lambda=1$, $2$, and $4$ and at all momenta considered, the lowest excitation energy $\omega_0(q)$ lies above the threshold by at most $\ThresholdOffsetChiSixteen$ at $\chi=16$ and by at most $\ThresholdOffsetChiThirtyTwo$ at $\chi=32$, in units of the maximum of $\omega_-(q)$ [Fig.~\ref{fig:dispersion}(a)].  The observed deviations are consistent with a $1/\xi$ scaling.

To compare the line shape with the exact result at $\lambda=4$ and $q=3n$, we convolve the poles of $S(q,\omega)$ with a Gaussian of standard deviation $\sigma=1$, which is \SigmaWidthPct\% of the width of the continuum at this momentum.  The resulting line shape reproduces the peak at the threshold and the broad continuum above it, and agrees with the exact result within \LineDevChiThirtyTwo\% of the peak height at $\chi=32$ and within \LineDevChiSixtyFour\% at $\chi=64$ [Fig.~\ref{fig:dispersion}(b)].  At $\chi=32$ the static structure factor and the first frequency moment, which is fixed by the f-sum rule, agree with their exact values within a relative deviation of $\SumRuleDevMax$.  The deviation of the line shape therefore lies in the distribution of spectral weight over frequency.  This deviation comes from the finite bond dimension: at finite $\chi$, the excitation ansatz represents the continuum by discrete poles.  Near the threshold, where the weight is concentrated, the spacing of the two lowest poles decreases from $\PoleSpacingChiThirtyTwo$ at $\chi=32$ to $\PoleSpacingChiSixtyFour$ at $\chi=64$, illustrating the improved spectral resolution with increasing bond dimension.

\paragraph{Conclusion.}
We have extended TMC to the continuum using the gap-basis MPS, an ansatz based on an orthonormal expansion of the wave function in the interparticle gaps.  In the limit $M\to\infty$, this ansatz contains every cMPS of the same bond dimension.  A single function, the Laplace transform of the transfer matrix, provides access to the interaction energy, the correlations, and the excitation spectrum.  This formulation allows us to apply standard iMPS algorithms directly in the continuum at a computational cost cubic in the bond dimension.  In particular, we can efficiently optimize the ground state using VUMPS and compute the dynamical structure factor at real frequencies using the excitation ansatz without analytic continuation.  Our benchmarks demonstrate the high accuracy of this approach for both static and dynamical properties.

Our method can be directly applied to the calculation of dynamical correlations that have so far been accessible only through approximate analytical treatments or the analytic continuation of QMC data.  For electrons in quantum wires, bosonization and the random-phase approximation predict a maxon--roton-like plasmon dispersion at strong coupling~\cite{ChouDasSarma2020}.  Our approach allows us to test this prediction beyond these approximations by directly computing $S(q,\omega)$ at real frequencies.  Dipolar quantum gases~\cite{DePalo2008} provide another promising application of our approach.

\begin{acknowledgments}
\paragraph{Acknowledgments.}
We thank Yuchi He and Wei Tang for helpful discussions.  This project has received funding from the European Research Council (ERC) under the European Union's Horizon 2020 research and innovation programme (grant agreement No.\ 101001604).  We acknowledge the EuroHPC Joint Undertaking for awarding access to LUMI-G (Development Access, EHPC-DEV-2026D08-198) and Leonardo DCGP (Benchmark Access, EHPC-BEN-2026B08-001).  This work was also carried out on the Dutch national e-infrastructure with the support of SURF Cooperative.

\paragraph{Data availability.}
The data that support the findings of this article, together with the analysis scripts, are openly available~\cite{DataZenodo}.

\paragraph{AI disclosure.}
Large language models (Claude Opus, Claude Fable, and GPT-Astra) assisted with coding, code execution, testing, and editing of the manuscript text.  Q.~Y. reviewed the output and tested the code.  All authors are responsible for the final content.
\end{acknowledgments}

\bibliography{refs}

\FloatBarrier
\clearpage
\onecolumngrid
\begin{center}
\textbf{End Matter}
\end{center}
\vspace{0.2cm}
\twocolumngrid
\label{sec:end-matter}

\paragraph{Density correlations and their Laplace transform $G(s)$.}
Here we show that the function $G(s)$ of Eq.~\eqref{eq:eint} is the Laplace transform of the density correlation function $u(x)=n\,g(x)=\langle\rho(x)\rho(0)\rangle/n$, the density of particles at a distance $x$ to the right of a given particle.  The first neighbor contributes $\bra L\mathcal T(x)\ket R$ to $u(x)$, where $\mathcal T(r)=A(r)\otimes\bar A(r)$ is the single-gap transfer matrix.  For the second neighbor, the distance is the sum of two consecutive gaps, $x=r_1+r_2$.  Integrating over the first gap yields the contribution
\[
\int_0^x\!\dd r\,\bra L\mathcal T(r)\mathcal T(x-r)\ket R=\bra L(\mathcal T*\mathcal T)(x)\ket R.
\]
More generally, the contribution of the $\ell$th neighbor involves the $\ell$-fold convolution $\mathcal T^{*\ell}=\mathcal T*\cdots*\mathcal T$.  Summing over all neighbors to the right, we obtain
\begin{equation}
u(x)=\sum_{\ell\geq1}\bra L\mathcal T^{*\ell}(x)\ket R.
\label{eq:ux}
\end{equation}
By the convolution theorem, the Laplace transform turns $\mathcal T^{*\ell}(x)$ into $T(s)^\ell$, where $T(s)=\int_0^\infty\dd r\,e^{-sr}\mathcal T(r)$.  The sum over $\ell$ thus becomes a geometric series,
\begin{equation}
\begin{aligned}
G(s)&=\int_0^\infty\!\dd x\,e^{-sx}\,u(x)=\sum_{\ell\geq1}\bra LT(s)^\ell\ket R\\
&=\bra{L}T(s)\bigl[1-T(s)\bigr]^{-1}\ket{R},
\end{aligned}
\label{eq:Gu}
\end{equation}
which reproduces the last line of Eq.~\eqref{eq:eint}.  On the imaginary axis, $s=iq$, the particles to the right of a given particle contribute $G(iq)$, those to the left contribute its complex conjugate, and the particle itself contributes 1, so that $S(q)=1+2\operatorname{Re}G(iq)$ for $q\neq0$.

\paragraph{Potential energy.}
The potential energy per particle is $e_{\rm pot}=\int_0^\infty\dd x\,V(x)\,u(x)$.  For a pair potential $V(x)=\int_0^\infty\dd s\,v(s)\,e^{-sx}$, exchanging the order of integration yields $e_{\rm pot}=\int_0^\infty\dd s\,v(s)\,G(s)$, the second line of Eq.~\eqref{eq:eint}.  For the Coulomb potential, the uniform neutralizing background must be included.  At large distances, $u(x)$ approaches $n$, so that $G(s)=n/s+O(1)$ at small $s$, and the term $n/s$ carries the divergent energy $\int^\infty\dd x\,n/x$ of a gas that is not neutral.  The neutralizing background cancels this divergence, which yields the subtraction of $n/s$ in Eq.~\eqref{eq:eint}.

Equation~\eqref{eq:eint} applies to any potential with a Laplace representation, that is, a continuous sum of exponentials, because $e_{\rm pot}$ is linear in $V$.  Potentials without such a representation, such as a Gaussian $e^{-ax^2}$, can be approximated on $x\geq0$ to arbitrary accuracy by such continuous sums, with a weight $v(s)$ that need not be positive, so that the same approach should apply.  Oscillatory potentials such as $\cos(Qx)/x^\alpha$ correspond to complex $s=t\pm iQ$ with $t\geq0$, where $T(s)$ is still defined.  TMC has already been applied to such couplings on a lattice~\cite{Yang2026TransferMatrixFunctions}, and we leave the continuum case for future work.

\paragraph{Integral over $s$.}
We evaluate the integral over $s$ in Eq.~\eqref{eq:eint} using a Gauss--Legendre rule of order 8 on the interval $0\leq s\leq2^{-5}$ and on each successive interval $2^k\leq s\leq2^{k+1}$ above it.  To evaluate $G(s)$ in Eq.~\eqref{eq:eint}, we compute $[1-T(s)]^{-1}\ket R$ by iteratively solving the corresponding linear system.  Both ends of the $s$ axis require care.  At small $s$, the leading eigenvalue of $T(s)$ approaches 1, and the linear solve with $1-T(s)$ becomes ill conditioned; we therefore treat the contribution of this eigenvalue, the pole $n/s$, analytically and solve only on its complement.  At large $s$, the factor $e^{-sx}$ restricts the integrand to short distances.  For the inverse-square potential, nodes with $s>64$ therefore contribute only through the nearest neighbor, $\ell=1$, and we evaluate their contribution as a one-site term.  For the wire potential, whose weight $v(s)=e^{-b^2s^2}$ decays rapidly, we truncate the rule at $s=10/b$, where $v(s)=e^{-100}$, and compute the reported energies with a rule of order 14.  These choices do not affect the results: for the Calogero--Sutherland gas, raising the order of the rule from 8 to 12, doubling the number of nodes above $s=64$, or moving the boundary $s=64$ to $32$ or $128$ changes the energy by less than one part in $\QuadChangeInv$, two orders of magnitude below the smallest deviation from the exact energy, $\ExtrapDevMax$.

\paragraph{Kinetic energy in the gap coordinates.}
We now derive the kinetic energy of Eq.~\eqref{eq:eint} and the contact interaction term.  In the gap coordinates of the ansatz, the position $x_i$ enters two gaps, $r_i$ and $r_{i+1}$.  Hence $\partial_{x_i}=\partial_{r_i}-\partial_{r_{i+1}}$, and the kinetic energy operator becomes $\sum_i(-\partial_{r_i}^2+\partial_{r_i}\partial_{r_{i+1}})$.  The kinetic energy per particle, $\tfrac12\langle\lvert\partial_{x_i}\Psi\rvert^2\rangle$, splits into diagonal and cross terms.  The two diagonal terms together yield $\bra LT_{\mathcal K}\ket R$, while the two complex-conjugate cross terms combine into $-\operatorname{Re}\bra LT_{\mathcal D^{\mathsf T}}T_{\mathcal D}\ket R$.  A contact interaction $\gamma n\,\delta(x)$ acts only at the boundary $r_i=0$ of a gap and adds the one-site term $(\gamma n/2)\bra LT_{\mathcal C}\ket R$ to the energy per particle, with $\mathcal C_{m'm}=\psi_{m'}(0)\psi_m(0)$.

\paragraph{cMPS limit.}
The cMPS is a special case of the gap-basis MPS, and Eq.~\eqref{eq:Gu} reproduces its known density correlation function and interaction energy.  A uniform cMPS is defined as $\operatorname{tr}\mathcal P\exp\{\int\dd x\,[X+Y\hat\psi^\dagger(x)]\}\ket0$, with the path ordering $\mathcal P$, the $\chi\times\chi$ matrices $X$ and $Y$ (often denoted $Q$ and $R$) and the field creation operator $\hat\psi^\dagger(x)$~\cite{VerstraeteCirac2010}.  Expanding the path-ordered exponential in powers of $Y$ inserts one factor $Y$ per particle and a factor $e^{Xr}$ per gap $r$, so that the amplitude is $(\cdots A(r_1)A(r_2)\cdots)$ with $A(r)=e^{Xr}Y$, and for $M\to\infty$ the ansatz~\eqref{eq:state} contains every cMPS of the same bond dimension.  With $\mathbb X=X\otimes1+1\otimes\bar X$ and $\mathbb Y=Y\otimes\bar Y$, the transfer matrix of a single gap is $\mathcal T(r)=e^{\mathbb Xr}\,\mathbb Y$, and its Laplace transform is $T(s)=(s-\mathbb X)^{-1}\mathbb Y$.  Because $1-T(s)=(s-\mathbb X)^{-1}(s-\mathbb T)$, with the transfer-matrix generator $\mathbb T=\mathbb X+\mathbb Y$ of the cMPS, the geometric series of Eq.~\eqref{eq:Gu} sums to $T(s)[1-T(s)]^{-1}=(s-\mathbb T)^{-1}\mathbb Y$.  The fixed points of $T(0)$ are $\ket R=\ket r$ and $\bra L=n^{-1}\bra l\,\mathbb Y$, where $\bra l$ and $\ket r$ are the zero modes of $\mathbb T$ with $\langle l|r\rangle=1$, and $n=\bra l\,\mathbb Y\ket r$ is the density.  Hence
\begin{equation}
\begin{aligned}
G(s)&=n^{-1}\bra l\,\mathbb Y(s-\mathbb T)^{-1}\mathbb Y\ket r,\\
u(x)&=n^{-1}\bra l\,\mathbb Y e^{\mathbb Tx}\,\mathbb Y\ket r,
\end{aligned}
\label{eq:cmps}
\end{equation}
where the second expression, the inverse Laplace transform of the first, is the cMPS density correlation function.  Multiplied by $n$ and integrated with $V(x)$, it yields the cMPS interaction energy per unit length, $n\,e_{\rm pot}$, of Haegeman \emph{et al.}~\cite{HaegemanCMPS2013}.

\paragraph{Dynamical structure factor.}
To obtain $S(q,\omega)$ from the excitation ansatz, we start from the definition
\begin{equation}
S(q,\omega)=-\frac{1}{\pi N}\operatorname{Im}\bra\Psi\rho_q(z-H+E_0)^{-1}\rho_q^\dagger\ket\Psi,
\label{eq:sqw}
\end{equation}
with $z=\omega+i0^+$, the ground-state energy $E_0$, and the number of particles $N\to\infty$.  Following the tangent-space Krylov method~\cite{Kovalska2026}, we replace $H-E_0$ by its projection $H_{\rm eff}(q)$ onto the space of the excitation ansatz and evaluate the resolvent $\bra\Psi\rho_q[z-H_{\rm eff}(q)]^{-1}\rho_q^\dagger\ket\Psi$ as a finite sum of poles with a Krylov iteration started from $\rho_q^\dagger\ket\Psi$.  To resolve the low-energy poles, we apply the Krylov iteration to the shifted inverse of $H_{\rm eff}(q)$.

The initial state $\rho_q^\dagger\ket\Psi$ can be represented exactly within the excitation ansatz: setting $B=A_C$ in Eq.~\eqref{eq:exc}, with the center tensor $A_C$ of the ground state, yields $\rho_q^\dagger\ket\Psi$, because the mixed canonical form centered at any particle $j$ reproduces $\Psi$.  The projection therefore changes neither its norm, $\bra\Psi\rho_q\rho_q^\dagger\ket\Psi/N=S(q)$, nor its energy, $\bra\Psi\rho_q(H-E_0)\rho_q^\dagger\ket\Psi/N$, which the f-sum rule fixes to $q^2/2$ for an exact ground state; these are the zeroth and first frequency moments of $S(q,\omega)$.  The higher moments involve $(H-E_0)\rho_q^\dagger\ket\Psi$, which has components on states that differ from the ground state in more than one tensor, and the projection drops these components.  This projection error limits the accuracy of $S(q,\omega)$ and decreases as the variational space of the excitation ansatz grows with $\chi$~\cite{Kovalska2026}.

\begin{figure}[t]
\centering
\includegraphics[width=\columnwidth]{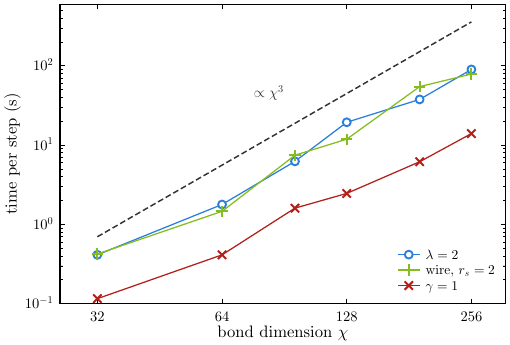}
\caption{Cost of the optimization.  Median wall time per VUMPS step over the first six steps, on four processor cores, against the bond dimension $\chi$.  The dashed line is proportional to $\chi^3$.  Symbols show the Calogero--Sutherland gas, spin-polarized electrons in a wire of width $b=a_B^*$, and the Lieb--Liniger gas with $M=24$.}
\label{fig:cost}
\end{figure}

\paragraph{Computational cost.}
The complexity of the method is $O(M\chi^3)$ per iteration of a linear solve.  Each quadrature node $s$ used to evaluate the integral in Eq.~\eqref{eq:eint} requires its own solve with $1-T(s)$, and each iteration of this solve involves applying $T(s)$ to a $\chi\times\chi$ matrix.  The excitation ansatz requires analogous solves with $1-T(s\pm iq)$.  On four processor cores, one application of $T(s)$ with $M=48$ takes $\ApplMsChiOneTwentyEight$\,ms at $\chi=128$ and $\ApplMsChiTwoFiftySix$\,ms at $\chi=256$.  Between $\chi=96$ and $256$ this time grows as $\chi^{\ApplExponent}$.  The time per VUMPS step in Fig.~\ref{fig:cost} is this time multiplied by the number of applications per step, which changes by less than a factor of \ApplRatioWord{} between $\chi=32$ and $256$.

\paragraph{Optimization.}
We obtain the Luttinger parameter from five-point central differences of the energy with a step of $0.02\,n$, so we need the ground-state energy at prescribed densities with high precision.  The iMPS fixes the density only on average, through the mean gap $\langle r\rangle=\bra LT_r\ket R$, the expectation value of the one-site operator $r$, with $T_r=\int_0^\infty\dd r\,r\,\mathcal T(r)$.  We therefore minimize the energy with VUMPS~\cite{ZaunerStauber2018} at fixed $\langle r\rangle=1/n$, with the pressure as the Lagrange multiplier.  The decay rate $\kappa$ of the basis is a variational parameter, which we choose such that the energy is stationary with respect to $\kappa$.  To stabilize the iteration, we rescale each VUMPS update by a factor chosen by a line search, as in the mixing of a self-consistent-field calculation, and combine consecutive updates as in conjugate gradients.

\paragraph{Convergence checks.}
We test the convergence with respect to the basis size $M$ and, for the excitations, the number of Krylov steps.  For the ground state, the basis sizes $M=48$ for fermions and hard-core bosons and $M=32$ for bosons with a contact interaction resolve $A(r)$ both near contact and at large distances.  For the Lieb--Liniger gas at $\gamma=1000$, the energies obtained with $M=32$ and $48$ agree within a relative deviation of $\BasisMDiffMax$ at $\chi=128$ and $192$.  For the excitations, the squared norm per particle of $\rho_q^\dagger\ket\Psi$ in the gauge-fixed parametrization of the ansatz~\cite{Haegeman2012,Vanderstraeten2019TangentSpace} with $M$ basis functions reproduces $S(q)$ to within $\NormSqDev$, which confirms that this parametrization represents $\rho_q^\dagger\ket\Psi$.  Doubling the number of Krylov steps to 160 changes the line shape in Fig.~\ref{fig:dispersion}(b) by less than $\KrylovLineChange$ of the peak height at $\chi=32$ and $64$, and enlarging the basis to $M=64$ changes it at $\chi=32$ by less than $\BasisLineChange$.  The remaining deviation from the exact line shape comes primarily from the projection discussed above and decreases with increasing $\chi$.

\end{document}